\documentclass[conference]{IEEEtran}
\usepackage[utf8]{inputenc}
\usepackage[T1]{fontenc}
\usepackage{cite}
\usepackage{amsmath}
\usepackage{graphicx}
\usepackage{booktabs}
\usepackage{array}
\newcolumntype{L}[1]{>{\raggedright\arraybackslash}p{#1}}
\usepackage{url}
\usepackage[dvipsnames]{xcolor}
\usepackage{tikz}
\usetikzlibrary{arrows.meta,positioning,fit,calc,backgrounds}
\usepackage[hidelinks]{hyperref}

\tikzset{
  lyr/.style={draw,rounded corners=1.5pt,align=center,inner sep=2pt,font=\scriptsize},
  box/.style={draw,align=center,inner sep=2pt,font=\scriptsize},
  ar/.style={-{Latex[length=1.5mm,width=1.2mm]}},
  dar/.style={-{Latex[length=1.5mm,width=1.2mm]},dashed},
}

\begin{document}

\title{Loosely Coupled Quantum--HPC Hybrid Computing on the Miyabi Supercomputer: Experience with SQC and Prefect}

\author{
\IEEEauthorblockN{Yao Hu, Kazuya Yamazaki, Shinji Sumimoto}
\IEEEauthorblockA{Information Technology Center\\The University of Tokyo, Japan\\hu@cc.u-tokyo.ac.jp}
\and
\IEEEauthorblockN{Kengo Nakajima}
\IEEEauthorblockA{Information Technology Center, The University of Tokyo, Japan\\RIKEN Center for Computational Science, Japan}
}

\maketitle

\begin{abstract}
Quantum--HPC hybrid computing divides a computation between a supercomputer and a quantum computer.
Running it on a production supercomputer needs a route from the compute nodes to the quantum computers and a mechanism that runs the HPC steps and the quantum steps in order.
This paper describes such a platform on the Miyabi supercomputer at the University of Tokyo.
For the route, we ported SQC, the software of the JHPC-quantum project for Fugaku, to both partitions of Miyabi.
Five programming routes, from Qiskit to CUDA-Q, lead to the quantum computers at RIKEN: the IBM Heron system ibm\_kobe and the Quantinuum system Reimei.
Which of them a route can reach depends on the OpenQASM version it produces.
The environment also follows the move of SQC to RIKEN single sign-on.
For the order of steps, we use the open-source, Prefect-based framework qcsc-prefect on the mdx cloud platform and extend it with a route through SQC.
What to run, how to run it, where to run it and which quantum backend to use are kept in separate named settings.
The design is loosely coupled: HPC work and quantum work on Miyabi run as separate batch jobs.
The quantum backend and the HPC partition can therefore be switched without changing the workflow.
We compare both parts with their documented use on Fugaku.
Two use cases with different task structures, warmstart and quantum-selected configuration interaction (QSCI), run on the same general part of the framework, including runs on ibm\_kobe.
This is a system and experience report and does not evaluate performance.
We discuss the remaining issues: environment generations, credentials in multi-step workflows, and the start-up wait of each job.
\end{abstract}


\section{Introduction}
\label{sec:intro}

Quantum computers are expected to complement supercomputers in fields such as combinatorial optimization and quantum chemistry.
Current quantum computers, however, are limited in the number of qubits and in their error rates.
They cannot yet solve large problems on their own.
In quantum--HPC hybrid computing, a supercomputer and a quantum computer each take the part they do best.
It has therefore attracted attention as a practical way to use quantum computers.
There are three typical patterns.
In the first, an HPC optimization loop evaluates a quantum circuit many times.
In the second, an HPC computation gives a good initial value to a quantum circuit.
In the third, an HPC computation processes samples produced by a quantum computer.

The Miyabi supercomputer~\cite{miyabi}, operated jointly by the University of Tokyo and the University of Tsukuba, has been in operation since January 2025~\cite{sugai2025miyabi}.
The University of Tokyo takes part in the JHPC-quantum project~\cite{jhpc-quantum}, which connects supercomputers to the quantum computers installed at RIKEN.
This paper describes the software platform that lets Miyabi use these quantum computers.

Running a hybrid computation needs two things.
The first is a route that carries requests from the HPC compute nodes to the quantum computers.
The second is a mechanism that runs the HPC steps and the quantum steps in a given order and passes data between them.
If the second is left to the users' shell scripts, every change of the compute resource or the quantum backend means rewriting the whole script.
We provide the first with SQC, the software of the JHPC-quantum project, which we ported to Miyabi.
We provide the second with the workflow engine Prefect~\cite{prefect}, which runs on the mdx cloud platform~\cite{mdx}.

The contributions of this paper are as follows.

\begin{enumerate}
\item We built an SQC environment on Miyabi.
Users can reach the quantum computers through five programming routes: Qiskit, TKET, the SQC C API, sqcsub and CUDA-Q.
The environment follows the move of SQC to RIKEN single sign-on in October 2026.
\item We extended the open-source framework qcsc-prefect~\cite{qcsc-prefect} with a route to quantum computers through SQC, and deployed it on mdx and Miyabi.
The settings are separated into blocks, and HPC work and quantum work on Miyabi run as separate batch jobs.
\item We ran two use cases with different task structures, warmstart and QSCI, on the same general part of the framework, including runs on the ibm\_kobe quantum computer.
\end{enumerate}

This is a system and experience report.
It describes how the platform is built and used, and it does not evaluate performance.

Section~\ref{sec:related} reviews related work.
Section~\ref{sec:overview} gives an overview of the environment, Section~\ref{sec:sqc} describes the SQC environment, and Section~\ref{sec:prefect} describes the workflow integration with Prefect.
Section~\ref{sec:usecases} presents the two use cases.
Section~\ref{sec:discussion} discusses the design and the remaining issues, and Section~\ref{sec:conclusion} concludes the paper.

This paper is an extended English version of a Japanese technical report\footnote{Y.~Hu, K.~Yamazaki, S.~Sumimoto, and K.~Nakajima, ``Building a Quantum-HPC Hybrid Computing Environment with SQC and Prefect Workflows on the Supercomputer Miyabi'' (in Japanese), IPSJ SIG Technical Report, Vol.2026-HPC-207, No.30, Dec.~2026.}~\cite{hu2026ipsj}.

\section{Background and Related Work}
\label{sec:related}

\subsection{Quantum-Centric Supercomputing}
\label{sec:rw-qcsc}

Several recent methods divide a quantum chemistry calculation between a quantum computer and a supercomputer.
In QSCI, the quantum computer samples electron configurations, and a classical computer diagonalizes the Hamiltonian in the subspace that the selected configurations span~\cite{qsci}.
Sample-based quantum diagonalization (SQD) follows the same division of labor and has been run with IBM Heron processors and Fugaku~\cite{sqd}.
A closed-loop study ran SQD on an on-premises Heron processor and the full Fugaku system, beyond the scale of exact diagonalization~\cite{shirakawa2027closed}.
Sample-based Krylov quantum diagonalization builds the subspace from quantum Krylov states and was run on Heron together with the Frontier supercomputer~\cite{yu2025skqd}.
Kanazawa et al.\ ran a closed-loop SQD workflow that combines IBM quantum computers with diagonalization on Miyabi-C~\cite{kanazawa2025observability}.
Kumar et al.\ extended qcsc-prefect, the framework that this paper also uses, and ran its SQD workflow on several HPC systems, including Fugaku and Miyabi-G~\cite{kumar2026broken}.
IBM has proposed a reference architecture for quantum-centric supercomputers in three phases~\cite{seelam2026refarch}.
The phases are quantum computers as offload engines inside an HPC center, heterogeneous systems connected by middleware, and fully co-designed systems.
The environment in this paper is an instance of the second phase: Miyabi reaches quantum computers at another institution through middleware.
The studies above focus on algorithms and scale.
This paper focuses on the environment and the workflow layer that let such calculations run on a production supercomputer.

\subsection{Integration at the Resource-Manager Level}
\label{sec:rw-sched}

One way to integrate quantum computers is through the resource manager of the HPC system.
QRMI makes on-premises and cloud quantum backends a Slurm resource, controlled through SPANK plugins, so that they are scheduled together with classical nodes~\cite{bacher2025qrmi}.
Esposito et al.\ ran a hybrid workload with an emulated quantum device as one MPMD job~\cite{esposito2023hybrid}.
They then used Slurm heterogeneous jobs to reduce the time in which the quantum device sits idle.
The Munich Quantum Software Stack at LRZ combines adapters for programming frameworks, a scheduler integrated with the HPC system, an MLIR-based compiler and a standard device interface~\cite{burgholzer2026mqss}.
Viviani et al.\ argue that resource allocation and scheduling on hybrid HPC and quantum clusters have received less attention than software stacks and compilation~\cite{viviani2025elephant}.
A recent survey of nine production stacks also describes the JHPC-Quantum stack~\cite{shehata2026openqse}.
In that stack, a lightweight SQC scheduler sits between the HPC resources and the quantum computers and gives priority to requests from HPC.
The survey separates two kinds of integration.
In workflow-centric integration, classical and quantum stages are coordinated at stage boundaries.
In accelerator-centric integration, an HPC program calls quantum kernels during its run.
Our design is workflow-centric.
The PBS scheduler of Miyabi does not know about the quantum computers, and a quantum job is an ordinary batch job.

\subsection{Workflow Systems and Middleware}
\label{sec:rw-wf}

General workflow systems for HPC, such as Parsl, build task graphs in Python and run them through interchangeable executors~\cite{babuji2019parsl}.
Pilot-Quantum applies the pilot model to quantum--HPC workloads: placeholder jobs are queued through Slurm, and its own agents place tasks inside them~\cite{mantha2025pilotq}.
The Quantum Framework (QFw) of ORNL provides one interface to several simulators and a cloud quantum computer~\cite{chundury2025qfw}.
It runs its services in a separate component of a Slurm heterogeneous job.
Tierkreis represents hybrid programs as dataflow graphs~\cite{sivarajah2022tierkreis}.
Seitz et al.\ used Tierkreis on Fugaku and reached Reimei and ibm\_kobe through the SQC submission tools, with HPC steps submitted through PJM~\cite{seitz2026multiqpu}.
RIKEN has also developed a Python workflow system with a job-submission layer for quantum--HPC applications on systems with different submission interfaces~\cite{pornmaneerattanatri2026workflow}.
The work closest to ours is the observability architecture of Kanazawa et al.~\cite{kanazawa2025observability}.
It runs Prefect on mdx, submits PBS jobs to Miyabi over SSH and mounts the file system of Miyabi on mdx.
Its quantum jobs go to IBM quantum computers through Qiskit Runtime, and its focus is the collection of run data.
Our workflows use the same arrangement of mdx and Miyabi.
They are built on qcsc-prefect~\cite{qcsc-prefect}, an open-source framework of the Qiskit community that separates the settings into blocks.
Our work differs in the route to the quantum computers.
Quantum jobs run as batch jobs on Miyabi and reach the machines at RIKEN through SQC.
One workflow can therefore target backends of different vendors.

\subsection{Quantum Software Stacks}
\label{sec:rw-stack}

Users reach quantum computers through programming frameworks such as Qiskit~\cite{qiskit}, TKET~\cite{tket} and CUDA-Q~\cite{cudaq}.
XACC provides a system-level infrastructure for heterogeneous quantum--classical computing~\cite{mccaskey2020xacc}.
Circuits are exchanged in OpenQASM~2~\cite{cross2017openqasm} or OpenQASM~3~\cite{cross2022openqasm3}.
Our environment does not add a new stack.
It makes five existing routes available on Miyabi through the C API of SQC (Section~\ref{sec:routes}).

\section{System Overview}
\label{sec:overview}

\subsection{Three Layers}
\label{sec:layers}

\begin{figure}[tb]
\centering
\begin{tikzpicture}[font=\scriptsize,node distance=2mm]
\node[lyr,fill=gray!8,minimum width=66mm,minimum height=7mm] (pf)
  {mdx: Prefect workflow engine\\{\tiny execution order and data passing}};
\node[lyr,fill=gray!4,below=5mm of pf,minimum width=66mm,minimum height=17mm] (mi) {};
\node[font=\tiny,anchor=north west] at ([shift={(1mm,-0.7mm)}]mi.north west) {Miyabi compute nodes};
\node[box,fill=white,minimum width=26mm] (mc) at ([shift={(-16mm,3mm)}]mi.center) {Miyabi-C (x86\_64)};
\node[box,fill=white,minimum width=26mm] (mg) at ([shift={(16mm,3mm)}]mi.center) {Miyabi-G (aarch64)};
\node[box,fill=gray!15,minimum width=58mm] (sqc) at ([shift={(0mm,-4.5mm)}]mi.center)
  {SQC {\tiny (C API / RPC scheduler / gRPC broker)}};
\draw[ar] (mc) -- (mc |- sqc.north);
\draw[ar] (mg) -- (mg |- sqc.north);
\node[lyr,fill=gray!8,below=6mm of mi,minimum width=66mm,minimum height=7mm] (qc)
  {Quantum computers: ibm\_kobe / Reimei / reimei-simulator};
\draw[ar] (pf) -- node[right,font=\tiny,pos=0.42] {PBS job submission (files shared by sshfs)} (mi);
\draw[ar] (sqc.south) -- node[right,font=\tiny,pos=0.45] {internal gRPC} (qc.north);
\end{tikzpicture}
\caption{Overview of the quantum--HPC hybrid environment on Miyabi. From top to bottom: the workflow layer on mdx, the Miyabi compute nodes that run SQC, and the quantum computers.}
\label{fig:overview}
\end{figure}
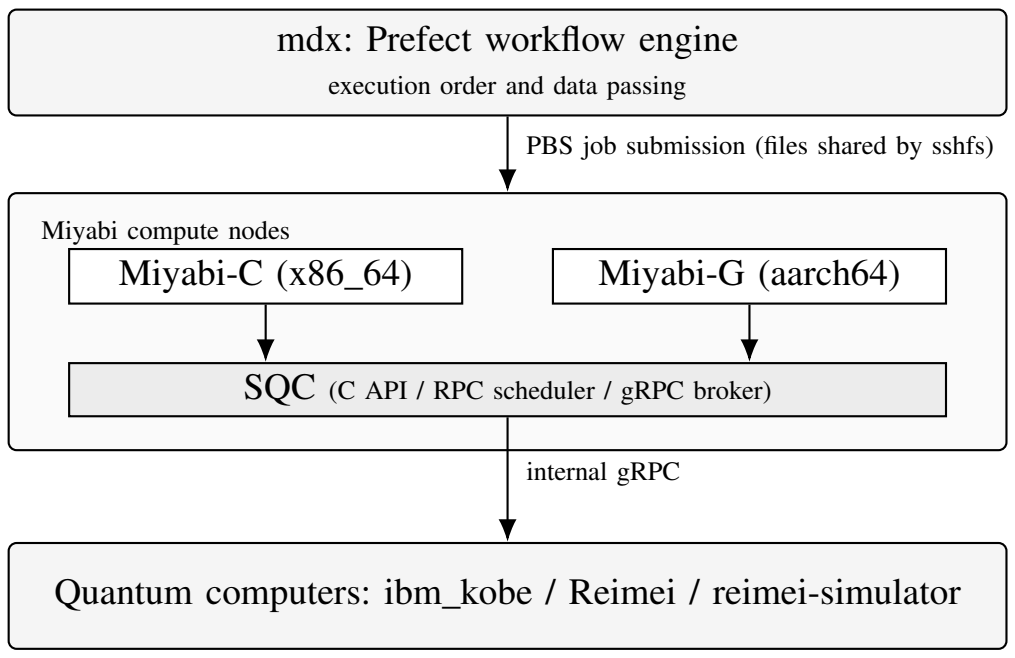

Fig.~\ref{fig:overview} shows the overall structure of the environment.
It has three layers.
The top layer is the workflow engine Prefect~\cite{prefect}.
It runs on mdx, a cloud platform for data science that is operated jointly by Japanese national universities and research institutes~\cite{mdx}.
Prefect decides the order of the HPC jobs and the quantum jobs, and it passes data between them.
The middle layer is Miyabi~\cite{miyabi}, a supercomputer operated by the Joint Center for Advanced High Performance Computing (JCAHPC).
JCAHPC is run jointly by the Information Technology Center of the University of Tokyo and the Center for Computational Sciences of the University of Tsukuba.
Miyabi has two partitions.
Miyabi-G has 1,120 nodes with the NVIDIA GH200 Grace Hopper Superchip, and Miyabi-C has 190 nodes with two Intel Xeon Max 9480 processors each.
The HPC computations run on these compute nodes.
SQC also runs there and carries requests from programs on Miyabi to the quantum computers.
The bottom layer is the quantum computers themselves.

The login nodes of Miyabi cannot reach the network of the quantum computers.
Quantum jobs therefore go through the compute nodes.
In other words, a quantum job on the SQC route is an ordinary batch job on Miyabi.

\subsection{Target Quantum Computers}
\label{sec:qcs}

This paper targets two quantum computers introduced in 2025 under the JHPC-quantum project~\cite{jhpc-quantum}, and one simulator.
Table~\ref{tab:qc} lists them.
ibm\_kobe is an IBM Quantum System Two with a superconducting IBM Heron processor of 156 qubits.
It started operation in June 2025 at the RIKEN Center for Computational Science (R-CCS) in Kobe~\cite{riken-ibmkobe2025}.
Reimei is a trapped-ion system designed by Quantinuum and installed on the RIKEN Wako campus~\cite{reimei}.
Reimei also has a simulator, reimei-simulator.

\begin{table}[tb]
\caption{Target quantum computers. All are reached through SQC; reimei-sim.\ is reimei-simulator.}
\label{tab:qc}
\centering
\footnotesize
\begin{tabular}{@{}lccc@{}}
\toprule
 & ibm\_kobe & Reimei & reimei-sim. \\
\midrule
Technology & superconducting & trapped ion & simulator \\
Processor & IBM Heron & System Model H2 & --- \\
Qubits & 156 & 56 & --- \\
Location & RIKEN, Kobe & RIKEN, Wako & RIKEN, Wako \\
Used here & yes & no & yes \\
\bottomrule
\end{tabular}
\end{table}

Reimei has been upgraded from the 20-qubit System Model H1 to the 56-qubit System Model H2.
RIKEN marked the completion of the upgrade in November 2026~\cite{riken-reimei2026}.
This paper does not use the real Reimei.
Through SQC, it uses only ibm\_kobe and reimei-simulator.
The simulator path of the QSCI use case (Section~\ref{sec:qsci}) uses Qiskit Aer instead, which does not go through SQC.
ibm\_kobe can also be reached through IBM Cloud and the IBM Quantum Runtime.
This paper covers only the route through SQC.

\subsection{Programming Environments}
\label{sec:routes}

Table~\ref{tab:routes} lists the programming environments on Miyabi and the quantum computers that each one can use.
There are five routes: Qiskit~\cite{qiskit}, TKET~\cite{tket}, the SQC C API, sqcsub, and CUDA-Q~\cite{cudaq}.
All five go through the C API layer of SQC (Section~\ref{sec:sqc}).
The routes differ because the quantum computers accept different versions of OpenQASM.
ibm\_kobe requires OpenQASM~3, and the circuit must be transpiled on the client side.
The Reimei backends accept OpenQASM~2.0 and compile the circuit on the server side.
TKET and CUDA-Q produce OpenQASM~2.0, so they cannot target ibm\_kobe.

\begin{table}[tb]
\caption{Programming environments and the quantum computers they can use.}
\label{tab:routes}
\centering
\footnotesize
\begin{tabular}{@{}lcccl@{}}
\toprule
Route & ibm\_kobe & Reimei & reimei-sim. & Interface \\
\midrule
Qiskit & yes & yes & yes & Python \\
TKET & no & yes & yes & Python (pytket) \\
C API & yes & yes & yes & C \\
sqcsub & yes & yes & yes & OpenQASM file, CLI \\
CUDA-Q & no & yes & yes & sqcbackend target \\
\bottomrule
\end{tabular}
\end{table}

\section{SQC Environment on Miyabi}
\label{sec:sqc}

\subsection{Software Stack}
\label{sec:stack}

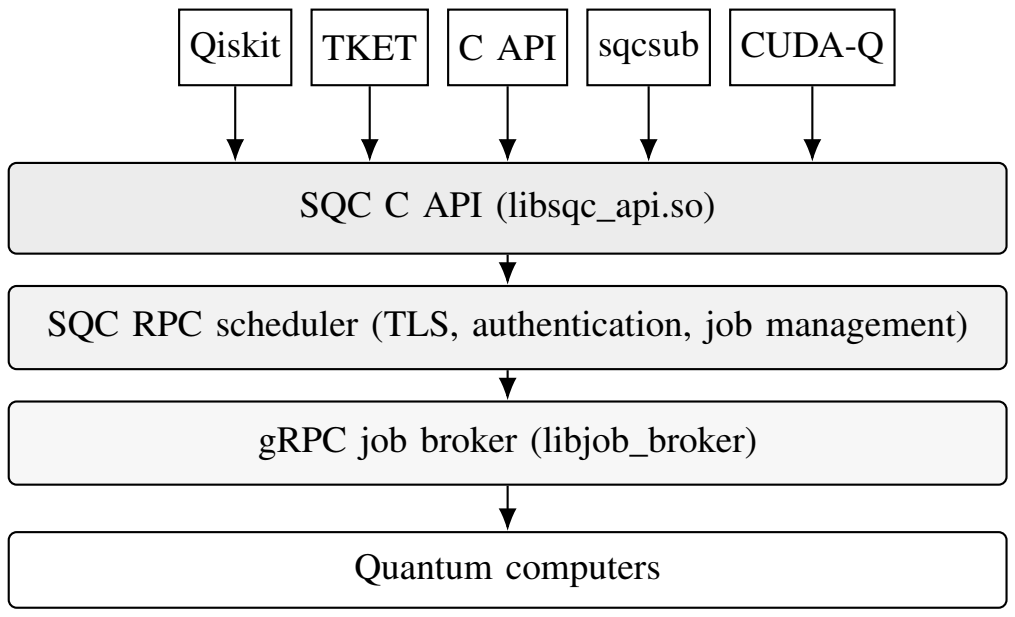
\begin{figure}[tb]
\centering
\begin{tikzpicture}[font=\scriptsize]
\node[box,fill=white,minimum height=5mm] (q1) at (0,0) {Qiskit};
\node[box,fill=white,minimum height=5mm,right=1.2mm of q1] (q2) {TKET};
\node[box,fill=white,minimum height=5mm,right=1.2mm of q2] (q3) {C API};
\node[box,fill=white,minimum height=5mm,right=1.2mm of q3] (q4) {sqcsub};
\node[box,fill=white,minimum height=5mm,right=1.2mm of q4] (q5) {CUDA-Q};
\node[lyr,fill=gray!15,below=5mm of q3,minimum width=66mm,minimum height=6mm] (capi)
  {SQC C API (libsqc\_api.so)};
\node[lyr,fill=gray!10,below=2mm of capi,minimum width=66mm,minimum height=5.5mm] (rpc)
  {SQC RPC scheduler (TLS, authentication, job management)};
\node[lyr,fill=gray!6,below=2mm of rpc,minimum width=66mm,minimum height=5.5mm] (brk)
  {gRPC job broker (libjob\_broker)};
\node[lyr,fill=white,below=3mm of brk,minimum width=66mm,minimum height=5mm] (dev)
  {Quantum computers};
\foreach \n in {q1,q2,q3,q4,q5} { \draw[ar] (\n) -- (\n |- capi.north); }
\draw[ar] (capi) -- (rpc);
\draw[ar] (rpc) -- (brk);
\draw[ar] (brk) -- (dev);
\end{tikzpicture}
\caption{Software stack of SQC and the five routes. All five routes go through the same C API layer.}
\label{fig:sqc}
\end{figure}

SQC is the software of the JHPC-quantum project for calling quantum computers from Fugaku~\cite{jhpcq-docs}.
We ported it to Miyabi.
SQC has three components stacked on each other (Fig.~\ref{fig:sqc}).
The bottom component is the gRPC job broker.
It is a gRPC and HTTPS communication layer with a C interface, and it carries requests to the quantum backends.
Above it, the SQC RPC scheduler handles RPC sessions, TLS, authentication (MUNGE, JWT and mutual TLS) and job scheduling.
The top component is the SQC C API, the library that user programs link against.
All five routes of Section~\ref{sec:routes} go through this layer.
The components are built in the same order: broker, scheduler, then C API.

The environments for Miyabi-C and Miyabi-G are fully separate.
Miyabi-C is x86\_64 and Miyabi-G is aarch64 (NVIDIA Grace).
Each partition has its own Spack environment name, build tree and paths of the Python virtual environments, so the build products of the two architectures never mix.
The rest of this section uses Miyabi-C as the example.
The steps for Miyabi-G are the same except for points specific to aarch64, such as the GNU compilers, the target \texttt{target=aarch64} and the path of OpenSSL.

\subsection{Build by the Administrators}
\label{sec:build}

The SQC environment is built in a shared area of the project, so general users can use it without building anything.
The build has four steps: system packages with Spack~\cite{spack}, the SQC components, the Python virtual environments, and a plugin for CUDA-Q.
In the code below, the shared area is written as \texttt{/work/<proj>/share}.

\par\smallskip\noindent\begin{minipage}{\columnwidth}\footnotesize
\begin{verbatim}
# Install Spack and create a dedicated environment
cd /work/<proj>/share
git clone -b v1.1.1 --depth=1 \
    https://github.com/spack/spack.git spack-v1.1.1/
. spack-v1.1.1/share/spack/setup-env.sh
spack env create   sqc_20260616
spack env activate sqc_20260616

# Install the system packages
spack install --add util-linux-uuid cmake libtool \
  pkg-config openssl curl zip unzip python@3.11 \
  target=x86_64
\end{verbatim}
\end{minipage}\par\smallskip

Spack is installed at a fixed version, and the system packages go into a dedicated environment whose name carries a date (here, \texttt{sqc\_20260616}).
On Miyabi-C, \texttt{target=x86\_64} is given explicitly so that Spack does not pick a wrong microarchitecture.
The script \texttt{build\_sqc.sh} builds the SQC components.
With an argument, it rebuilds only one component.

\par\smallskip\noindent\begin{minipage}{\columnwidth}\footnotesize
\begin{verbatim}
cd /work/<proj>/share/qcsched/SQC/sqc_20260616
./build_sqc.sh        # all components, in order
./build_sqc.sh capi   # rebuild the C API only
\end{verbatim}
\end{minipage}\par\smallskip

There are four Python virtual environments, one for each route group, so that their dependencies do not conflict.
All four carry the same date suffix, which shows the generation of the environment.
On Miyabi-G the names end with \texttt{-g}.

\par\smallskip\noindent\begin{minipage}{\columnwidth}\footnotesize
\begin{verbatim}
VENV=/work/<proj>/share/venv
python -m venv $VENV/qiskit-sqc-260616 # Qiskit
python -m venv $VENV/tket-sqc-260616   # TKET
python -m venv $VENV/sqc-260616        # C API
python -m venv $VENV/cudaq-sqc-260616  # CUDA-Q

source $VENV/qiskit-sqc-260616/bin/activate
pip install qiskit_ibm_runtime_jhpcq-*.whl \
            qiskit_sqc_runtime-*.whl
\end{verbatim}
\end{minipage}\par\smallskip

Only the CUDA-Q route needs extra work.
CUDA-Q itself is installed from the official NVIDIA wheel.
Then the target \texttt{sqcbackend}, which calls SQC, is built as a plugin and placed next to the official targets.
CUDA-Q does not need a full rebuild, because the official wheel is built from the same upstream commit as \texttt{sqcbackend}, so the ABI matches.
The implementation for Fugaku could not be used as it is, and we made three changes.
First, it uses the standard \texttt{sample\_result} constructor so that the class layout does not change.
Second, it includes \texttt{gmp.h} as C++ before the \texttt{extern "C"} block.
Third, it disables the import of \texttt{dynamics.integrators}, which crashes on nodes without an NVIDIA driver.

\subsection{Authentication through RIKEN SSO}
\label{sec:auth}

Since 19 October 2026, SQC accepts only access tokens issued by the RIKEN single sign-on service (SSO).
Tokens from the earlier identity provider, obtained with the script \texttt{fetch\_jwt.py}, are still issued, but SQC rejects them at job submission.
Users now obtain tokens with \texttt{jhpcq-token}, a tool of the JHPC-quantum project.
The tool is written in pure Python with the standard library only.
We copied it unchanged into the shared area, and one copy serves both partitions.
The SQC libraries did not need a rebuild, because the token file stays at the same place (Table~\ref{tab:auth}).

\begin{table}[tb]
\caption{Token handling before and after the move to RIKEN SSO.}
\label{tab:auth}
\centering
\footnotesize
\begin{tabular}{@{}L{0.2\columnwidth}L{0.34\columnwidth}L{0.36\columnwidth}@{}}
\toprule
 & Until 18 Oct.\ 2026 & From 19 Oct.\ 2026 \\
\midrule
Tool & \texttt{fetch\_jwt.py} & \texttt{jhpcq-token} \\
Sign-in & user name and password & URL and code in the user's browser; e-mail one-time password or passkey \\
Expiry & obtain a new token & \texttt{ensure} renews the token only when needed \\
Token file & \nolinkurl{~/.sqc_rpc_sched/jwt.token} & unchanged \\
\bottomrule
\end{tabular}
\end{table}

Users run the tool on a login node before they submit a job.

\par\smallskip\noindent\begin{minipage}{\columnwidth}\footnotesize
\begin{verbatim}
TOK=/work/<proj>/share/qcsched/SQC/jhpcq-token
# First time only: sign in to RIKEN SSO
$TOK/jhpcq-sqc-init
$TOK/jhpcq-token login
# Before each submission: keep at least 12 hours
$TOK/jhpcq-token ensure --min-validity 43200
\end{verbatim}
\end{minipage}\par\smallskip

The command \texttt{login} prints a URL and a code.
The user opens the URL in a browser on their own computer, enters the code, and signs in with an e-mail one-time password or a passkey.
The command \texttt{ensure} renews the access token only if less than the given time remains.
The margin should cover the queue wait plus the run time of the job; 43,200 seconds is 12 hours.
An access token lasts at most 24 hours.
The stored refresh session expires after 7 days without use, or after 30 days at most.
After that, the user signs in again with \texttt{login}.
The home directory is shared by Miyabi-C and Miyabi-G, so one sign-in serves both partitions.
Users must not copy the stored credentials between systems such as Fugaku and Miyabi.
Refresh tokens can be used only once, so two copies break each other.

\subsection{Job Submission by Users}
\label{sec:user}

General users work with the shared environment.
They only make sure that their token is valid and then submit jobs.

\par\smallskip\noindent\begin{minipage}{\columnwidth}\footnotesize
\begin{verbatim}
SQCDIR=/work/<proj>/share/qcsched/SQC/sqc_20260616
TOK=/work/<proj>/share/qcsched/SQC/jhpcq-token
# 1) Keep enough time on the token
$TOK/jhpcq-token ensure --min-validity 43200
# 2) Copy a sample and its job script, then submit
cp -a $SQCDIR/sample-qiskit.py .
cp -a $SQCDIR/test-reimei-simulator-qiskit.sh .
qsub test-reimei-simulator-qiskit.sh
\end{verbatim}
\end{minipage}\par\smallskip

Each job script loads its Python virtual environment by itself, so users do not activate it before submission.
Standard output and standard error appear in the current directory when the job ends, and \texttt{qstat} shows the job state.

Users who only want to run a circuit, without writing a program, can use \texttt{sqcsub}.
It is a command-line client that submits an OpenQASM file as it is.
We also provide \texttt{sqcsub-run}, a wrapper that runs \texttt{sqcsub} from a login node in one command.
The login node cannot reach the quantum computers.
\texttt{sqcsub-run} therefore generates a PBS job, submits it and waits for it with \texttt{qsub -W block=true}, and then prints the result.
To the user, it looks like a synchronous command.

\par\smallskip\noindent\begin{minipage}{\columnwidth}\footnotesize
\begin{verbatim}
/work/<proj>/share/qcsched/SQC/sqcsub-run \
    --qpu reimei-simulator --ifile bell.qasm \
    --nqubits 2 --nshots 100
\end{verbatim}
\end{minipage}\par\smallskip

Before submission, \texttt{sqcsub-run} checks that the OpenQASM version matches the target backend.
The option \texttt{-{}-sys c|g} selects the partition.
Results go to files with a time stamp, so runs at the same time do not overwrite each other.

\subsection{Choosing a Route}
\label{sec:choose}

All five routes go through the same C API layer.
The choice between them depends on what the user already has.
Existing Qiskit code goes to the Qiskit route, and pytket code goes to the TKET route.
An existing HPC application in C or C++ calls the C API directly.
A user who only wants to try a circuit needs the fewest steps with \texttt{sqcsub}.
A user who wants to switch between a GPU state-vector simulation and a real machine with the same code uses CUDA-Q.
TKET and CUDA-Q cannot target ibm\_kobe, as shown in Table~\ref{tab:routes}.

\subsection{Comparison with Fugaku}
\label{sec:fugaku-env}

SQC came from Fugaku, and the JHPC-quantum project publishes user guides for it there~\cite{jhpcq-docs}.
Table~\ref{tab:fugaku-env} compares how the environment is used on the two systems.
The job scripts have the same structure on both systems.
A script \texttt{backend\_setup.sh} sets the connection to the target backend.
The job then activates the virtual environment and runs the program.
The main difference is who builds the environment.
On Fugaku, each user creates their own virtual environment with a setup script.
On Miyabi, the administrators build shared virtual environments for each route, and users only check their token and submit jobs.

\begin{table}[tb]
\caption{Use of the SQC environment on Fugaku and on Miyabi. Fugaku follows the public user guides~\cite{jhpcq-docs}.}
\label{tab:fugaku-env}
\centering
\footnotesize
\begin{tabular}{@{}L{0.19\columnwidth}L{0.35\columnwidth}L{0.35\columnwidth}@{}}
\toprule
 & Fugaku & Miyabi (this work) \\
\midrule
Nodes & pre/post servers (x86\_64) and A64FX compute nodes & Miyabi-C (x86\_64) and Miyabi-G (aarch64) compute nodes \\
Scheduler & Slurm (pre/post), PJM (compute nodes) & PBS \\
SQC libraries & provided in a shared directory & ported, built for each architecture in the project's shared area \\
Python environments & each user runs \texttt{venv\_setup.sh} & shared, built by the administrators for each route \\
Spack & system Spack, \texttt{spack load} & dedicated Spack v1.1.1 with dated environments \\
\bottomrule
\end{tabular}
\end{table}

\section{Prefect-Based Workflow Integration}
\label{sec:prefect}

\subsection{Why a Workflow Engine}
\label{sec:why-wf}

With the SQC environment of Section~\ref{sec:sqc}, programs on Miyabi can use the quantum computers.
A hybrid computation, however, also has to run the HPC steps and the quantum steps in order and pass data between them.

The usual way to couple programs in HPC is to allocate several jobs at the same time.
The jobs stay resident and talk to each other directly through a communication library.
An implementation with the system-wide communication library WaitIO is an example~\cite{waitio}.
With a workflow engine, a job is submitted only for the step that needs it.
The steps pass data through files and return values.
Table~\ref{tab:resident} compares the two approaches.

\begin{table}[tb]
\caption{Resident communication and the workflow approach.}
\label{tab:resident}
\centering
\footnotesize
\begin{tabular}{@{}L{0.2\columnwidth}L{0.33\columnwidth}L{0.37\columnwidth}@{}}
\toprule
 & Resident communication & Workflow \\
\midrule
Jobs & allocated together, stay resident & submitted only for the step that needs it \\
Coupling & jobs talk to each other directly & files and return values \\
Waiting & wait for the partner's reply & poll for the end of the job \\
Suits & tightly coupled computations & external services that take a request and return later \\
\bottomrule
\end{tabular}
\end{table}

A quantum computer is an external service.
A program sends a request and then waits for the result.
Keeping our own jobs resident does not shorten this wait.
Allocating several jobs at the same time also means waiting in the queue until the resources for all of them are free.
When each step is submitted on its own, it holds only the resources it needs, and only for as long as it needs them.
The cost is a start-up wait for each step.
This makes the workflow approach worse for computations with many small round trips.

\subsection{Separation of Settings into Blocks}
\label{sec:blocks}

Our workflows are built on qcsc-prefect~\cite{qcsc-prefect}, an open-source framework of the Qiskit community.
It uses the block mechanism of Prefect to keep settings apart.
Our workflows separate four kinds of settings.
They are what to run, how to run it, where to run it, and which quantum backend to use.
A block is a named group of settings that is stored on the Prefect server and can be loaded by its name.
Table~\ref{tab:blocks} lists the roles of the blocks.

\begin{table}[tb]
\caption{Roles of the Prefect blocks. The quantum backend is not a block type of its own. The workflow body only refers to block names and holds none of the settings.}
\label{tab:blocks}
\centering
\footnotesize
\begin{tabular}{@{}L{0.22\columnwidth}L{0.2\columnwidth}L{0.48\columnwidth}@{}}
\toprule
Block & Defines & Main fields \\
\midrule
Command & what to run & command name, key of the executable, default arguments \\
Execution profile & how to run it & nodes, MPI processes, threads, run time, commands run before the program, environment variables \\
HPC profile & where to run it & target system, queue, project, actual path of the executable \\
Quantum backend & which quantum backend & on the SQC route, one command block and one execution profile per backend \\
\bottomrule
\end{tabular}
\end{table}

The settings are split because what, how and where change independently.
Running the same script in another queue, or another script in the same queue, needs only a change of settings.
Only the HPC profile holds the actual path of the executable, so the workflow body does not depend on the environment.
As a result, a change of the quantum backend or of the HPC target leaves both the workflow body and the HPC code untouched.

qcsc-prefect has four main packages.
The package core provides common types and utilities.
The package blocks defines the block types.
The package adapters hides the differences between job schedulers, such as PBS on Miyabi, PJM on Fugaku and Slurm~\cite{slurm}.
The package executor submits the jobs and collects the results.
Because the adapters hide the scheduler, the code above them does not depend on the type of scheduler.
Our additions are the SQC route, the two use cases of Section~\ref{sec:usecases} and the orchestrator flow of Section~\ref{sec:parallel}.

\subsection{Job Submission Flow}
\label{sec:jobflow}

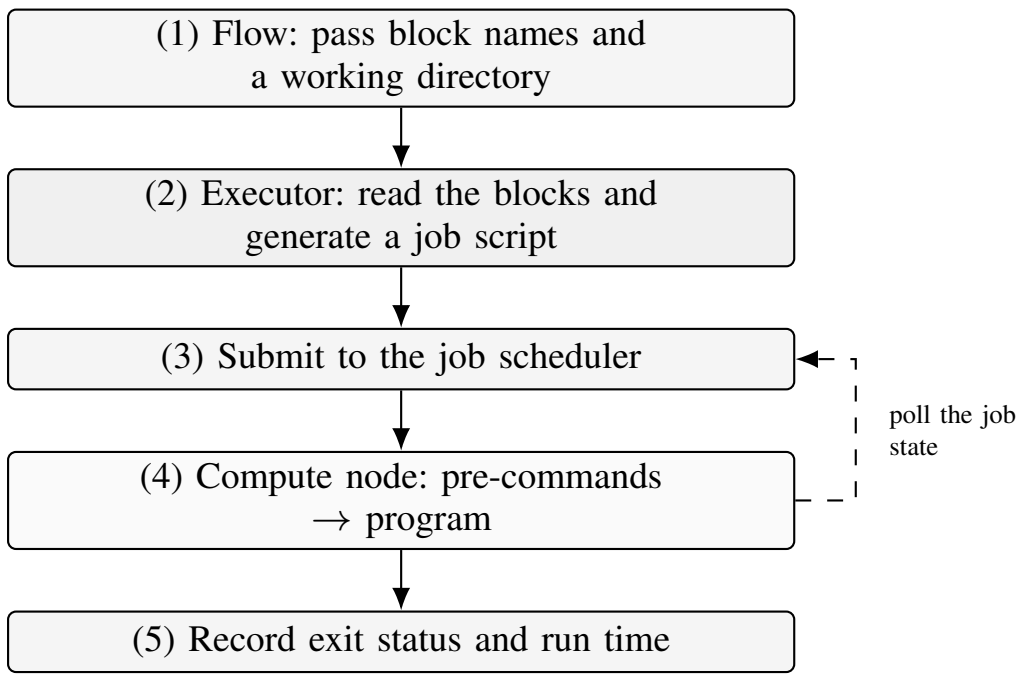
\begin{figure}[tb]
\centering
\begin{tikzpicture}[font=\scriptsize,node distance=3mm]
\node[lyr,fill=gray!8,minimum width=52mm,minimum height=5mm] (s1)
  {(1) Flow: pass block names and\\a working directory};
\node[lyr,fill=gray!12,below=4mm of s1,minimum width=52mm,minimum height=5mm] (s2)
  {(2) Executor: read the blocks and\\generate a job script};
\node[lyr,fill=gray!8,below=4mm of s2,minimum width=52mm,minimum height=4mm] (s3)
  {(3) Submit to the job scheduler};
\node[lyr,fill=gray!4,below=4mm of s3,minimum width=52mm,minimum height=4.5mm] (s4)
  {(4) Compute node: pre-commands\\$\rightarrow$ program};
\node[lyr,fill=gray!8,below=4mm of s4,minimum width=52mm,minimum height=4mm] (s5)
  {(5) Record exit status and run time};
\draw[ar] (s1) -- (s2);
\draw[ar] (s2) -- (s3);
\draw[ar] (s3) -- (s4);
\draw[ar] (s4) -- (s5);
\draw[dar] (s4.east) -- ++(4mm,0) |- (s3.east);
\node[font=\tiny,align=left,anchor=west] at ([xshift=5mm]$(s3.east)!0.5!(s4.east)$)
  {poll the job\\state};
\end{tikzpicture}
\caption{Job submission flow. The dashed arrow is the polling until the end of the job is detected.}
\label{fig:jobflow}
\end{figure}

Fig.~\ref{fig:jobflow} shows how the workflow submits a job and collects its result.
The entry point is a single function, \texttt{run\_job\_from\_blocks}.
The caller passes the names of the command block, the execution profile and the HPC profile, and a working directory.
The executor reads the three blocks, generates a job script and submits it to the scheduler.
It then asks the scheduler for the job state at a fixed interval, which is 10 seconds by default.
When the job ends, it records the exit status and the run time.

The generated job script stays in the working directory, so users can check later exactly which job was submitted.
The run times are also recorded automatically on the Prefect server as tables.
The time spent in each step can therefore be read directly from the server.
Tasks that may submit jobs must be written as asynchronous tasks.
If a synchronous task submits a job, it does not fit the record keeping of Prefect, and the task fails.

\subsection{The Workflow Body}
\label{sec:body}

The workflow body is short.
It only passes block names and a working directory and asks for a job to be submitted.
\begin{figure}[tb]
\footnotesize
\begin{verbatim}
from prefect import flow, task
from qcsc_prefect_executor.from_blocks import (
    run_job_from_blocks)

# what, how and where, given by block names
HPC = dict(
  command_block_name="hpc-command-miyabi-c",
  execution_profile_block_name=
      "hpc-execution-miyabi-c",
  hpc_profile_block_name="hpc-profile-miyabi-c")

# Task 1: MPI search, writes theta.bin
@task
async def run_hpc(work_dir):
    return await run_job_from_blocks(
        work_dir=work_dir, **HPC)

# Task 2: quantum side, one block set per backend
@task
async def run_qc(work_dir, target):
    name = f"miyabi-c-{target}"
    return await run_job_from_blocks(
        work_dir=work_dir,
        command_block_name=f"qc-command-{name}",
        execution_profile_block_name=
            f"qc-execution-{name}",
        hpc_profile_block_name=
            "hpc-profile-miyabi-c")

@flow
async def warmstart(work_dir, target):
    await run_hpc(work_dir)
    return await run_qc(work_dir, target)
\end{verbatim}
\caption{Outline of the warmstart workflow body, simplified from the actual code. The body names only blocks.}
\label{fig:body}
\end{figure}

Fig.~\ref{fig:body} shows the outline for the warmstart example of Section~\ref{sec:usecases}.
It is simplified from the actual code: options, error checks and the reading of the results are left out.

The code names no node count, no queue and no path of an executable.
All of these are in the blocks, and the workflow body holds only the block names.
To switch the quantum backend, only the value of \texttt{target} changes, and with it the blocks that are loaded.

The steps pass data in two ways.
Task return values carry the exit status of a job and other small values.
The shared file system carries larger data, such as \texttt{theta.bin} in the example.
Large arrays travel as files and not through Prefect, so the amount of data on the server stays small.

\subsection{Generating Blocks from One File}
\label{sec:toml}

Users do not create the blocks one by one by hand.
As in the examples of qcsc-prefect, all blocks and the run-time options are generated from one TOML file.
The file looks like this.

\par\smallskip\noindent\begin{minipage}{\columnwidth}\footnotesize
\begin{verbatim}
# system and location of the jobs
project  = "<proj>"
queue    = "regular-c"
work_dir = "/work/<proj>/${USER}/demo"

# quantum job (the only step that reaches the QPU)
qc_python   = "<venv>/qiskit-sqc-260616/bin/python"
qc_walltime = "01:00:00"

# environment for SQC (becomes the pre-commands)
sqc_release_dir = "<share>/SQC/sqc_20260616"
spack_env       = "sqc_20260616"

# name under which the block is stored
hpc_profile_block_name = "hpc-profile-miyabi-c"
\end{verbatim}
\end{minipage}\par\smallskip

Paths that differ between users keep \verb|${USER}| unexpanded in the stored block, and it is expanded at run time.
One Prefect server can therefore be shared by several users.
The settings for each backend are created for both the real machine and the simulator at once, and the choice is made at run time.
Switching the backend therefore never requires new blocks.

\subsection{Comparison with Fugaku}
\label{sec:fugaku-wf}

qcsc-prefect also supports Fugaku, and its tutorials describe both systems~\cite{qcsc-prefect}.
Table~\ref{tab:fugaku-wf} compares the execution model.
On both systems, the workflow uses the same three block types and is started by naming the blocks.
The adapters hide the different schedulers.
The command block can be shared, and moving a workflow from one system to the other means switching only the pair of execution profile and HPC profile.

\begin{table}[tb]
\caption{Execution of the workflow on Fugaku and on Miyabi, from the qcsc-prefect tutorials~\cite{qcsc-prefect} and our deployment.}
\label{tab:fugaku-wf}
\centering
\footnotesize
\begin{tabular}{@{}L{0.21\columnwidth}L{0.34\columnwidth}L{0.35\columnwidth}@{}}
\toprule
 & Fugaku & Miyabi (this work) \\
\midrule
Flow runs on & a pre/post node, in an interactive session & the mdx workflow client, reached by SSH \\
Prefect server & Prefect Cloud & on-premises server on mdx, or Prefect Cloud \\
Submission & \texttt{pjsub} (PJM) & \texttt{qsub} (PBS) from mdx; files shared by sshfs \\
Site fields in the HPC profile & group, resource group, cache of the file system & project, queue \\
\bottomrule
\end{tabular}
\end{table}

\subsection{Running Several Flows in Parallel}
\label{sec:parallel}

A single workflow can also be run many times at once.
An orchestrator flow reads a batch file that lists hybrid tasks, each with an HPC target (Miyabi-C or Miyabi-G) and an SQC backend.
It starts all of them at the same time as subflows of the warmstart workflow, with \texttt{asyncio.gather}.
Each subflow keeps its own record on the Prefect server, with the same detail as a single run.
The warmstart workflow itself is not changed.
In one recorded run, the orchestrator started three subflows at once, and each of them ran its two tasks.

\section{Use Cases}
\label{sec:usecases}

\subsection{Use Case 1: warmstart}
\label{sec:warmstart}

The first use case is warmstart.
In warmstart, the HPC side finds a good initial value, here a rotation angle $\theta$.
The quantum circuit is initialized with this value, and the quantum computation starts from that state.
The supercomputer does the preparation, and the quantum computer does the main run.

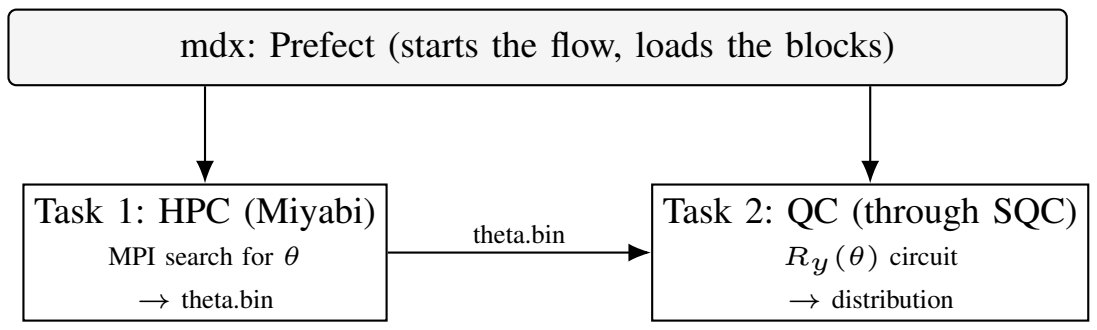
\begin{figure}[tb]
\centering
\begin{tikzpicture}[font=\scriptsize]
\node[lyr,fill=gray!8,minimum width=70mm,minimum height=5mm] (pf) {mdx: Prefect (starts the flow, loads the blocks)};
\node[box,fill=white,minimum width=23mm,minimum height=9mm] (t1)
  at ([shift={(-22mm,-11mm)}]pf.south)
  {Task 1: HPC (Miyabi)\\{\tiny MPI search for $\theta$}\\{\tiny $\rightarrow$ theta.bin}};
\node[box,fill=white,minimum width=23mm,minimum height=9mm] (t2)
  at ([shift={(22mm,-11mm)}]pf.south)
  {Task 2: QC (through SQC)\\{\tiny $R_y(\theta)$ circuit}\\{\tiny $\rightarrow$ distribution}};
\draw[ar] (t1) -- node[above,font=\tiny,inner sep=1.5pt] {theta.bin} (t2);
\draw[ar] ([xshift=-22mm]pf.south) -- (t1.north);
\draw[ar] ([xshift=22mm]pf.south) -- (t2.north);
\end{tikzpicture}
\caption{The warmstart workflow. The HPC side and the quantum side share only one parameter file on the shared file system.}
\label{fig:warmstart}
\end{figure}

Fig.~\ref{fig:warmstart} shows the workflow.
It has two tasks.
Task~1 is the HPC computation on Miyabi.
It searches for the best $\theta$ with MPI and writes the result to \texttt{theta.bin} as one 8-byte float64.
Task~2 is the quantum computation.
It builds an $R_y(\theta)$ circuit with this $\theta$ and samples it on a quantum computer to obtain the measurement distribution.
The only link between the HPC side and the quantum side is this one parameter file on the shared file system.
This minimal link lets each side be replaced on its own.

Task~1 runs a grid search over $\theta$.
It divides the interval $[0,\pi]$ into $2^{20}$ grid points.
At each point it evaluates $f(\theta)=(\cos^2(\theta/2)-p)^2$ and keeps the smallest value.
Here $\cos^2(\theta/2)$ is the probability of measuring 0 on a qubit after $R_y(\theta)$, and $p$ is its target value, 0.25 in this example.
Each rank receives a contiguous block of grid points.
The evaluations are independent, so there is no communication during the search.

\par\smallskip\noindent\begin{minipage}{\columnwidth}\footnotesize
\begin{verbatim}
// each rank handles one contiguous block
for (uint64_t i = 0; i < n; ++i) {
    double th = (start + i) * (PI / GRID_SIZE);
    double c  = std::cos(th * 0.5);
    double d  = c * c - TARGET_PROB;
    if (d*d < best) { best = d*d; best_th = th; }
}
struct { double cost; int rank; } lo{best,rank}, gl;
MPI_Allreduce(&lo, &gl, 1, MPI_DOUBLE_INT,
              MPI_MINLOC, MPI_COMM_WORLD);
MPI_Bcast(&best_th, 1, MPI_DOUBLE,
          gl.rank, MPI_COMM_WORLD);
\end{verbatim}
\end{minipage}\par\smallskip

\texttt{MPI\_MINLOC} finds the rank with the smallest cost, and that rank broadcasts its $\theta$.
Rank~0 then writes $\theta$ to \texttt{theta.bin}.
The objective here is cheap.
A heavier optimization on the HPC side could replace it without any change to the workflow or the quantum side.

Task~2 reads \texttt{theta.bin} from the shared file system.
It applies $R_y(\theta)$ to each of $N$ qubits, adds measurements, transpiles the circuit for the target backend and samples it.
On the SQC route, this quantum job is a second PBS job on Miyabi.
It reaches the quantum computer from the compute node through the internal gRPC connection.
For authentication it uses mutual TLS certificates, which the job's pre-commands set up, and the SSO token that the user prepared before submission.
The workflow does not renew the token.
The user therefore runs \texttt{jhpcq-token ensure} before starting the flow (Section~\ref{sec:auth}).

The flow starts on mdx.
Files move between mdx and Miyabi through an sshfs mount.
The mount shows the same absolute paths on both hosts, so the paths in the job scripts need no rewriting.
Some preparation is needed only once.
It consists of the sshfs mount, a Python virtual environment with the Prefect packages, a Prefect profile and sign-in, and the MPI binary on Miyabi.

\par\smallskip\noindent\begin{minipage}{\columnwidth}\footnotesize
\begin{verbatim}
# Build the MPI binary on Miyabi-C (x86_64, Intel)
mpiicpx -O3 -axSAPPHIRERAPIDS,CORE-AVX512 \
        -o bin/find_warmstart_theta \
        src/find_warmstart_theta.cpp
# Create the blocks and variables from the TOML file
python create_blocks_sqc.py \
       --config miyabi-c.sqc.toml
# Start the workflow, choosing the quantum backend
python flow_sqc.py --sqc-target reimei-simulator
\end{verbatim}
\end{minipage}\par\smallskip

The script \texttt{create\_blocks\_sqc.py} creates the three HPC blocks and the quantum blocks from the project, queue, working directory and SQC paths in the TOML file.
The script \texttt{flow\_sqc.py} runs the workflow with these blocks.
The Miyabi-C block names are the default, so a run on Miyabi-C needs only \verb|--sqc-target|.
Changing this option from reimei-simulator to ibm-kobe moves the run to the real machine, with the same workflow and the same HPC code.

The HPC side can be switched in the same way.
There is no dedicated option for the HPC target.
A target is only a separate TOML file and a separate block namespace.
To run on Miyabi-G, the user passes the binary built for aarch64 and the block names ending in \texttt{-miyabi-g}.
The field \texttt{resource\_class} (cpu or gpu) in the TOML file selects the PBS queue (regular-c or regular-g).
The route that runs the quantum job through IBM Cloud shares the same HPC blocks.
Only the workflow file and the quantum blocks differ.
A future HPC system can be added with a new TOML file and a new block namespace.

One recorded run on ibm\_kobe, from July 2026, shows the two tasks in the Prefect run record.
The whole run took 4 minutes 7 seconds.
Task~1 reported $\theta = 2.0944$~rad, which is $2\pi/3$.
At this angle $\cos^2(\theta/2) = 1/4$, which matches the target $p$.
Task~2 sampled 5 qubits with 4,096 shots on ibm\_kobe and finished normally.
This run was made before the move to RIKEN SSO.

\subsection{Use Case 2: QSCI}
\label{sec:qsci}

The second use case is quantum-selected configuration interaction (QSCI)~\cite{qsci}.
QSCI measures a state prepared by a quantum circuit and collects many bit strings.
It selects only the important electron configurations among them.
It then diagonalizes the Hamiltonian only in the small subspace that these configurations span.
The quantum computer does only the measurement.
The selection and the diagonalization run on the HPC side.
The same idea is studied as quantum-centric supercomputing~\cite{sqd}.
There, the quantum computer samples configurations and the supercomputer solves the subspace problem.

warmstart is the smallest example, with two tasks.
QSCI has more steps, with HPC steps both before and after the quantum step.
It shows that the same framework also handles a more complex structure.
This paper does not evaluate the accuracy of QSCI.
It describes only the structure and how the workflow runs.

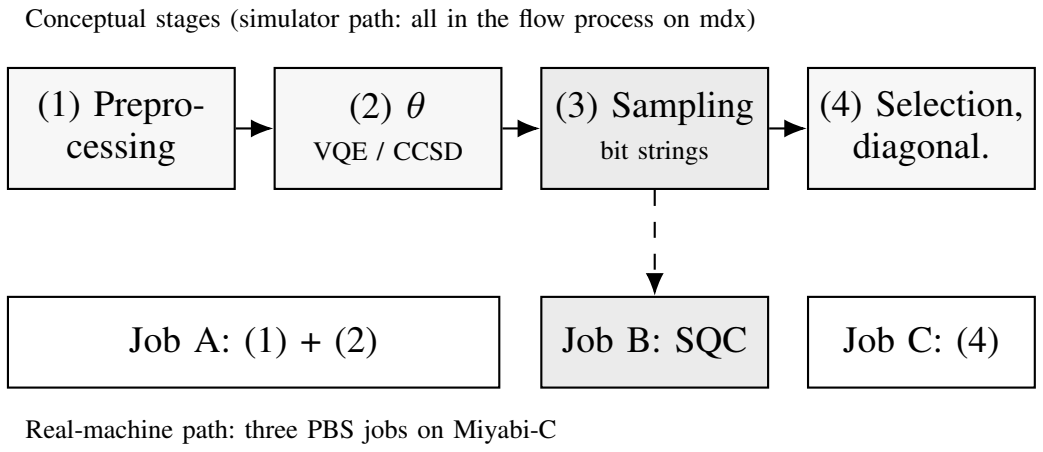
\begin{figure}[tb]
\centering
\begin{tikzpicture}[font=\scriptsize,node distance=2.5mm]
\node[box,fill=gray!6,minimum width=15mm,minimum height=8mm] (a) {(1) Prepro-\\cessing};
\node[box,fill=gray!6,right=of a,minimum width=15mm,minimum height=8mm] (b) {(2) $\theta$\\{\tiny VQE / CCSD}};
\node[box,fill=gray!16,right=of b,minimum width=15mm,minimum height=8mm] (c) {(3) Sampling\\{\tiny bit strings}};
\node[box,fill=gray!6,right=of c,minimum width=15mm,minimum height=8mm] (d) {(4) Selection,\\diagonal.};
\draw[ar] (a) -- (b);
\draw[ar] (b) -- (c);
\draw[ar] (c) -- (d);
\node[font=\tiny,anchor=south west] at ([yshift=1mm]a.north west) {Conceptual stages (simulator path: all in the flow process on mdx)};
\node[box,fill=white,minimum height=6mm,minimum width=32.5mm,anchor=north west] (ja) at ([yshift=-7mm]a.south west)
  {Job A: (1) + (2)};
\node[box,fill=gray!16,minimum height=6mm,minimum width=15mm,anchor=north] (jb) at ([yshift=-7mm]c.south) {Job B: SQC};
\node[box,fill=white,minimum height=6mm,minimum width=15mm,anchor=north] (jc) at ([yshift=-7mm]d.south) {Job C: (4)};
\node[font=\tiny,anchor=north west] at ([yshift=-0.8mm]ja.south west) {Real-machine path: three PBS jobs on Miyabi-C};
\draw[dar] (c.south) -- (jb.north);
\end{tikzpicture}
\caption{The QSCI workflow. Top: the four conceptual stages, which the simulator path runs in the flow process on mdx. Bottom: on the path to the real machine, preprocessing moves into the $\theta$ job, and the work runs as three PBS jobs on Miyabi-C. Only the sampling reaches the quantum computer.}
\label{fig:qsci}
\end{figure}

Conceptually, the workflow has four stages (Fig.~\ref{fig:qsci}).
The first stage preprocesses the molecule and prepares the integrals from an FCIDUMP file.
The second stage determines $\theta$, either fixed from CCSD amplitudes or optimized by VQE on CPUs.
The third stage measures bit strings.
It is the only stage that can reach a quantum computer.
The fourth stage selects configurations, diagonalizes the subspace and returns the energy.

The implementation has two paths for these stages.
On the simulator path, the four stages run as four tasks inside the flow process on mdx, and Qiskit Aer does the sampling.
On the path to the real machine, which is required for ibm\_kobe through SQC, the work runs as three PBS jobs on Miyabi-C.
The first job determines $\theta$ and also reads the FCIDUMP file, so preprocessing is not a separate task.
The second job samples through SQC, and the third job selects and diagonalizes.
On this path the flow host only submits the jobs and waits.
It passes only small JSON files and paths through the shared file system.

The stages are split for two reasons.
First, a stage is the unit of rerun, record and timing in the workflow framework, so the time of each stage is available directly.
Second, only the sampling stage touches the quantum computer.
To switch between a simulator and the real machine, the user changes only the sampling backend in the settings, and the matching path is selected automatically.

The script that runs on the compute nodes does not depend on the workflow framework.
It receives only $\theta$ and the molecular data, and it builds the quantum circuit inside the job.
If circuit objects were passed directly, the flow side and the compute-node side would need the same library versions, which would make updates of either environment harder.
Passing plain numerical arrays lets the two environments be updated independently.

As in warmstart, the settings are collected in a TOML file.
They include the FCIDUMP file of the molecule, the number of shots, the subspace size, the source of $\theta$ and the sampling backend.

\par\smallskip\noindent\begin{minipage}{\columnwidth}\footnotesize
\begin{verbatim}
# run conditions (stored as run-time options)
fcidump          = ".../h4.fcidump"
sampling_backend = "ibm_kobe_sqc" # "aer": simulator
shots            = 1024
theta_source     = "cpu_vqe"      # or "ccsd"
solver           = "local"        # or distributed
\end{verbatim}
\end{minipage}\par\smallskip

A run has two steps: create the blocks, then start the workflow.
The first step is needed only when the settings change.

\par\smallskip\noindent\begin{minipage}{\columnwidth}\footnotesize
\begin{verbatim}
# 1. Create the blocks (after a change of settings)
python create_blocks_qsci.py \
       --config miyabi-c.qsci.toml
# 2. Run (reads the stored settings)
python run_qsci.py
\end{verbatim}
\end{minipage}\par\smallskip

Run-time options can print the resolved settings without running, fix the number of threads of the numerical libraries, and write out the time of each stage.
The option for the number of threads exists because a multithreaded sum varies in its last digits with the order of addition.
The optimization of $\theta$ evaluates the objective many times, so these variations can add up and lead to a different $\theta$.

One recorded run on the path to the real machine, from October 2026, used ibm\_kobe for the sampling.
The Prefect run record shows the three PBS jobs.
The flow recorded the time of each job, including the queue wait.
The $\theta$ job took 23.2 seconds, the sampling job 59.1 seconds and the diagonalization job 22.3 seconds, 104.6 seconds in total.

\subsection{Comparison of the Two Use Cases}
\label{sec:compare}

Table~\ref{tab:compare} compares the two use cases.
They differ in the number of tasks and in where the quantum computer is reached.
Both still use the same separation of settings and the same job submission mechanism of Section~\ref{sec:prefect}.
Only the workflow body and the compute-node scripts change from one use case to the other.
The general part that submits jobs, waits for them and records them is untouched.

\begin{table}[tb]
\caption{The two use cases. The general part of the framework is shared; only the task structure and the compute-node scripts differ.}
\label{tab:compare}
\centering
\footnotesize
\begin{tabular}{@{}L{0.24\columnwidth}L{0.28\columnwidth}L{0.38\columnwidth}@{}}
\toprule
 & warmstart & QSCI \\
\midrule
Tasks & 2 & 4 stages (simulator path); 3 PBS jobs (real-machine path) \\
Data direction & HPC $\rightarrow$ QC & HPC $\rightarrow$ QC $\rightarrow$ HPC \\
Stage reaching the QC & all of Task 2 & sampling only \\
Data between steps & parameter file & return values and arrays; small files on the real-machine path \\
Main HPC work & MPI search & preprocessing, diagonalization \\
\bottomrule
\end{tabular}
\end{table}

\section{Discussion}
\label{sec:discussion}

Both parts of the platform put substitutability at the center of the design.
In the SQC environment, all five programming routes go through the C API layer.
Users can therefore use the quantum computers without large changes to their existing code.
In the Prefect workflows, what to run, how to run it, where to run it and which quantum backend to use are separate settings.
The HPC side and the quantum side can therefore be reused and tested independently.
The two use cases have different task structures and still run on the same general part of the framework.
This suggests that the separation is made at a granularity that does not depend on the use case.

The design also leaves operational issues.
The first is the management of environment generations.
The Spack environments and the Python virtual environments carry dates in their names, and each partition has its own copy.
Many environments must therefore be maintained at the same time.
The job scripts for users refer to these paths directly, so they must follow every update of the environment.

The second is the management of credentials.
With RIKEN SSO, the access token can now be renewed automatically before submission.
The renewal, however, runs on a login node before the job is submitted.
A workflow that submits its steps one after another must reserve, at the start, enough token lifetime for the queue waits and all its steps.
When the refresh session expires, a user must sign in again by hand.
The quantum jobs also use mutual TLS certificates, whose renewal is part of operations.
A way to renew credentials safely inside a running workflow remains future work.

The third is the start-up wait of each job.
In the workflow approach, a job is submitted only for the step that needs it, so every job adds a queue wait.
In the pattern where an HPC optimization loop evaluates a quantum circuit many times, this wait can dominate.
Deciding which computations should use the workflow approach, and when resident jobs are better, requires measurements of the waits in real use.

This paper has limitations.
It reports no performance evaluation; the three recorded runs only show that the workflows run end to end.
The real Reimei has not been used.
The comparison with Fugaku relies on public guides and tutorials, and the paper reports no run of our workflows there.

\section{Conclusion}
\label{sec:conclusion}

This paper described a quantum--HPC hybrid computing platform on the Miyabi supercomputer.
SQC lets Miyabi reach the quantum computers.
For SQC, we showed the three-layer software stack and the five programming routes.
We also showed the build by the administrators, the authentication through RIKEN SSO and the job submission by users.
The workflow engine Prefect on mdx runs the HPC computations on Miyabi and the quantum computations as one workflow.
Our workflows build on the open-source framework qcsc-prefect and add the route through SQC.
We showed their loosely coupled design with four kinds of settings and the internal flow of job submission.
We also compared both parts with their documented use on Fugaku.
Two use cases, warmstart and QSCI, with different task structures run on the same general part of the framework.

Future work starts with measuring run times and wait times in real use.
In particular, the share of the start-up wait of each job in the total cost decides where the workflow approach should be used.
We also plan to use Reimei after its upgrade.
Other plans are to apply the framework to the iterative pattern, in which an HPC optimization loop evaluates quantum circuits, and to renew credentials inside running workflows.

\section*{Acknowledgment}

This work is partially based on results obtained from the JHPC-quantum project commissioned by the New Energy and Industrial Technology Development Organization (NEDO).
The SQC environment described here is a port to Miyabi of software developed for Fugaku.
We thank everyone who provided the software and helped with the port.

\bibliographystyle{IEEEtran}
\bibliography{refs}

\end{document}